# Crystallization and phase transitions of nonlocal continuous medium

Igor Tomashevskii[1]

## ABSTRACT

First-order phase transformations of matter - sharp restructuring of matter configuration connected with slight variations of matter parameters - are one of the interesting physical phenomena. However, no general microscopic theory has yet been developed for them, and very few phase transitions can be calculated exactly. In this paper, this phenomenon is investigated for the one-dimensional nonlocal continuous medium with scalar interaction potentials $\varphi(r)$ that depend on the distance $r$ between elements of the medium and are absolutely integrable together with the derivatives (such medium is a realistic model of different physical, chemical and biological systems). We show that the spatially unbounded medium can be in different stable phase states depended only on sign properties of the Fourier transformation $\tilde{\varphi}(p)$ of the potential $\varphi(r)$. If $\tilde{\varphi}(p) > 0$ for all $p$, then the stable states are homogeneous; the medium is similar to a gas or a liquid with a very small surface tension. If $\tilde{\varphi}(p) < 0$ only for $p$ from some bounded set, then the stable states are crystal; moreover, if $p_*$ is a single local minimum point of the function $\tilde{\varphi}(p)$ and $\tilde{\varphi}(p_*) \approx 0$, then even slight variations of the potential $\varphi(r)$, which change the sign of $\tilde{\varphi}(p_*)$, trigger a homogeneous$\leftrightarrow$crystal phase transition in the medium. In the case where $\tilde{\varphi}(p) < 0$ for all $p$ from some unbounded set, the medium is unstable and is similar to a supercooled gas. We analyze the sign properties of the Fourier transformations of different potentials and the states of the mediums corresponding to them. We especially investigate phase transitions from homogeneous states to crystal states and strength properties of crystal states: we show that after some critical compression or tensile, the initial crystal state is destroyed. With respect to bounded mediums, we show that the medium tends to be spread if $\tilde{\varphi}(p) > 0$ for all $p$, tends to be stable if $\tilde{\varphi}(p) < 0$ only for $p$ from some bounded set, and is unstable and tends to be condensed into point fragments if $\tilde{\varphi}(p) < 0$ for all $p$ from some unbounded set.

[1] *Deceased 07 February 2022. The manuscript was prepared for publication by Dmitrii Tomashevskii, to whom correspondence should be addressed (tomashevdi@gmail.com).*

# I. INTRODUCTION

Phase transitions constitute a wide class of physical phenomenon. They are usually classified into discontinuous (first-order) phase transitions such as liquid -crystal transitions and continuous (second-order) phase transitions such as ferromagnetic-paramagnetic phase transitions or *He*I-*He*II transitions. Both types of transitions stem from the interactions of a large number of particles in a system, and do not appear in systems that are too small. However, the main features of continuous phase transitions in the vicinity of its critical point are independent from the microscopic details of the particle interactions because of the diverging correlation length of a system, and these transitions have a well-developed theoretical framework of the renormalization-group theory [1-4]. Contrariwise, first-order phase transitions depend essentially on the microscopic details of the system. They are actively studied theoretically and by computer simulation methods [5-13], but no general microscopic theory has yet been developed for them.

In the present paper, first-order and second-order phase transitions are investigated in microscopic details for the one-dimensional nonlocal continuous medium with an interaction potential $\varphi(r)$ depending on the distance $r$ between elements of the medium. Such medium can be seen as a many particles limit of discrete systems where particles interact through an interaction potential $\varphi(r)$ [14, 15]. If $\mu(x,t)$ is a non-negative density of the medium depending on the point $x$ and time $t$, the interaction energy of any two elements of the medium with masses (or other attributes) $dm = \mu(x,t)dx$ and $dm' = \mu(y,t)dy$ is

$$dU = \varphi(r)\,dm\,dm' = \mu(x,t)\varphi(|x-y|)\mu(y,t)dydx, \quad r = |x-y|, \tag{1.1}$$

the force acting from $dm'$ to $dm$ is equal to

$$df = -\varphi'_x(r)\,dm\,dm' = -\mu(x,t)\varphi'_x(|x-y|)\mu(y,t)dydx,$$

where $\varphi'_x(r) = \varphi'(r) \cdot \operatorname{sgn}(x-y)$ is a derivative of the function $\varphi(r)$ with respect to the variable $x$, and

$$dF = -\mu(x,t)dx \int\limits_{-\infty}^{\infty} \varphi'_x(|x-y|)\mu(y,t)dy \tag{1.2}$$

is the force acting from all matter to the element $dm = \mu(x,t)dx$. We assume that the medium resists ordered motion of its elements because of the disordered thermal motion or other reasons, and the force (1.2) causes the medium ordered motion with the velocity

$$v(x,t) = -\alpha \int_{-\infty}^{\infty} \varphi'_x(|x-y|)\mu(y,t)dy, \tag{1.3}$$

where $\alpha$ is some constant (we assume without loss of generality that $\alpha = 1$). A dynamic equation of the medium is automatically obtained from the ordinary continuity equation

$$\frac{\partial}{\partial t}\mu(x,t) + \frac{\partial}{\partial x}\left(\mu(x,t)v(x,t)\right) = 0, \ x \in (-\infty,\infty),$$

which guarantees the mass conservation and has the form

$$\frac{\partial}{\partial t}\mu(x,t) = \frac{\partial}{\partial x}\mu(x,t)\int_{-\infty}^{\infty} \varphi'_x(|x-y|)\mu(y,t)dy, \ x \in (-\infty,\infty). \tag{1.4}$$

Such approach is common (see [15-18]). Eq. (1.4) is used to model different physical, chemical, and biological systems [14, 18-28]. For some potentials, behavior patterns of spatially bounded mediums were investigated in [15-17, 27-34]. It was shown that for some interaction potentials, the spatially bounded medium forms stable fragments [15, 17, 32], for another potentials, the medium tends to be spread [17] or to be condensed in point fragments [15, 17, 28, 30, 31, 34].

In this paper, we focus on the phase states of the nonlocal continuous mediums with the potentials $\varphi(r)$ that are absolutely integrable (together with their derivatives):

$$\int_0^{\infty} |\varphi(r)|\,dr < \infty, \quad \int_0^{\infty} |\varphi'(r)|\,dr < \infty, \quad \int_0^{\infty} |\varphi''(r)|\,dr < \infty, \quad \int_0^{\infty} |\varphi'''(r)|\,dr < \infty. \tag{1.5}$$

These potential are realistic for physical applications, because for them the interaction energy and the interaction force acting between all the medium and any of its element are always finite, and the force acting between any two elements (together with its derivative) tend to zero as the distance between the elements tends to infinity.

Our main aim is to show that all properties of the medium depend only on sign properties of the Fourier transformation of the interaction potential $\varphi(r)$,

$$\tilde{\varphi}(p) = \frac{1}{\sqrt{2\pi}} \int_{-\infty}^{\infty} \varphi(|x|)\exp(-ipx)dx = \sqrt{2/\pi}\int_0^{\infty} \varphi(r)\cos(pr)dr, \ \ p \in (-\infty,\infty). \tag{1.6}$$

Namely we show that

1) if $\tilde{\varphi}(p) > 0$ for all $p$, then stable states of the unbounded medium are homogeneous ”liquid” (see Fig. 1(a)), and the bounded medium tends to be spread;

2) if $\tilde{\varphi}(p) < 0$ only for $p$ from some bounded set, then stable states of the unbounded medium are crystal (see Fig. 1c), and the bounded medium tends to be stable into one or more fragments,

3) if $\tilde{\varphi}(p) < 0$ for all $p$ from some unbounded set, then the medium is unstable and tends to be condensed into point fragments.

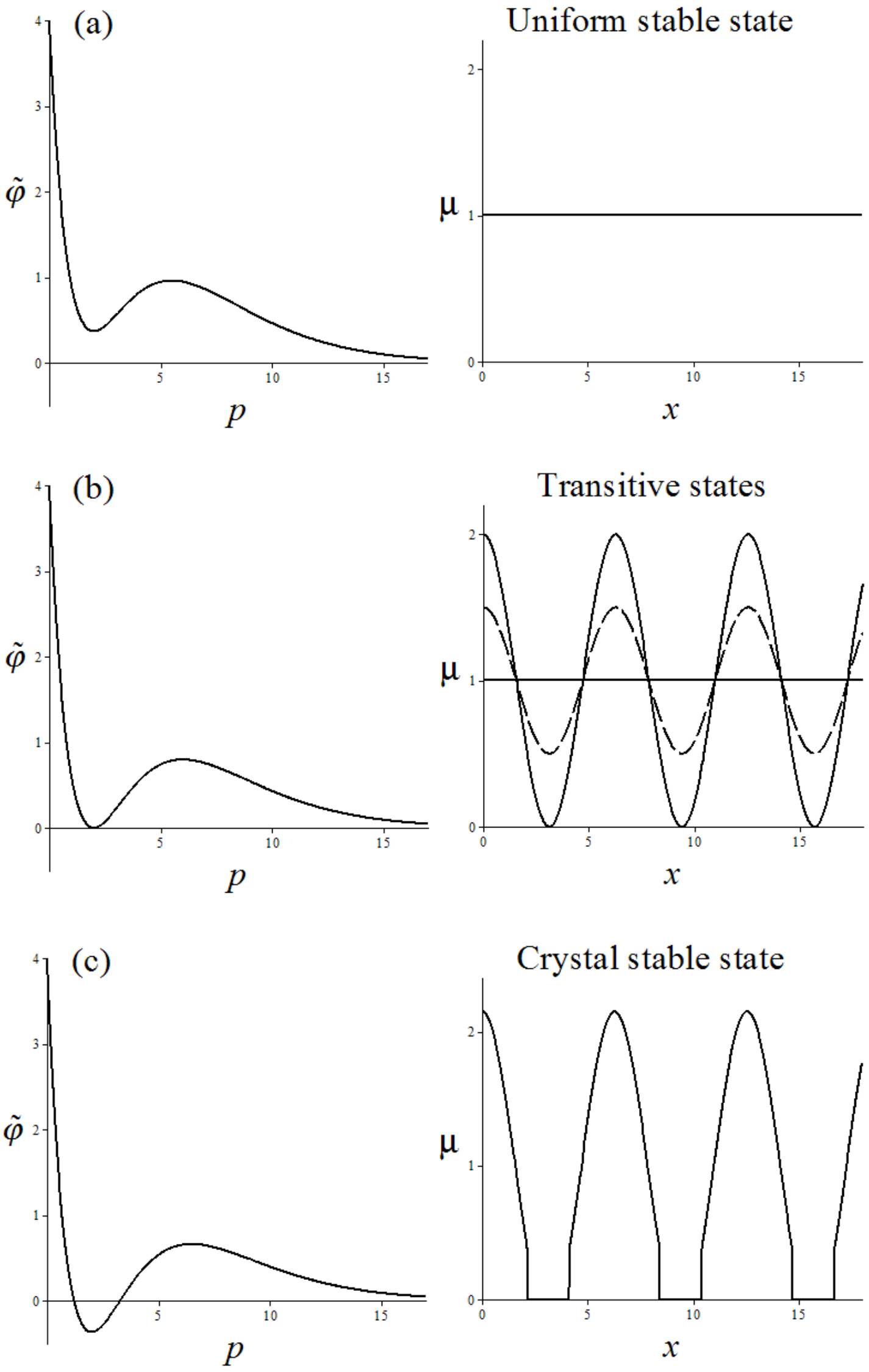

FIG. 1. The correspondence between equilibrium states of the infinite medium (right column) and the behavior of the Fourier transformation $\tilde{\varphi}(p)$ of the interaction potential $\varphi(r)$ of the medium (left column).

We analyze the sign properties of the Fourier transformations of different potentials from the class (1.5) in Sec. 5. We especially investigate phase transformations from homogeneous states to crystal states (see Fig. 1) and strength properties of the crystal states: we show that after some critical compression or tensile, the initial crystal state is destroyed.

Some important preliminary information and facts on equilibrium and stable states of the medium is presented below.

## II. PRELIMINARIES: EQUILIBRIUM AND STABLE STATES OF THE MEDIUM

The force (1.2) acting on any element $dm = \mu(x)dx$ of the medium must be equal to zero in equilibrium states. This leads to the equilibrium equation

$$\mu(x)\int_{-\infty}^{\infty} \varphi'_x(|x-y|)\mu(y)dy = 0, \quad \mu(x) \geq 0, \quad x \in (-\infty, \infty). \tag{2.1}$$

It is obvious that any solution of the equation

$$\int_{-\infty}^{\infty} \varphi'_x(|x-y|)\mu(y)dy = 0, \quad \mu(x) \geq 0, \quad x \in (-\infty, \infty). \tag{2.2}$$

is a solution of the equilibrium equation (2.1). Moreover, the following is true.

**Proposition 1.** *Let $\{p_k\}_{k=1}^{n}$ be a set of positive roots of the Fourier transformation $\tilde{\varphi}(p)$* (1.6)*. Then the function $\mu$:*

$$\mu(x) = \mu_0 + \sum_{k=1}^{n} \mu_k \cos(p_k x + \tau_k), \quad x \in (-\infty, \infty), \tag{2.3}$$

*is a solution of Eq.* (2.2)*, that is, $\mu$ is an equilibrium density. Here $\mu_0 > 0$, and $\mu_k$, $\tau_k$ are any real constants such that $\mu(x) \geq 0$ for all $x$* (see the proof in Appendix A).

The stable state of the medium is the equilibrium state with lowest energy. According to (1.1), for an integrable bounded density $\mu(x)$, the total energy of the medium can be written as

$$U = 1/2 \int_{-\infty}^{\infty} \int_{-\infty}^{\infty} \mu(x)\varphi(|x-y|)\mu(y)dx, \tag{2.4}$$

and for any redistribution of the medium:

$$\mu(x) \rightarrow \mu(x) + \delta\mu(x): \quad \int_{-\infty}^{\infty} \delta\mu(x)dx = 0, \; \mu(x) + \delta\mu(x) \geq 0, \tag{2.5}$$

the energy change is equal to

$$\delta U = \int_{-\infty}^{\infty} \int_{-\infty}^{\infty} \mu(x)\varphi(|x-y|)\delta\mu(y)dydx + 1/2 \int_{-\infty}^{\infty} \int_{-\infty}^{\infty} \delta\mu(x)\varphi(|x-y|)\delta\mu(y)dydx. \tag{2.6}$$

Using the Fourier transformations $\tilde{\varphi}(p)$, $\tilde{\mu}(p)$, and $\delta\tilde{\mu}(p)$ of $\varphi(|x|)$, $\mu(x)$ and $\delta\mu(x)$ (according to (2.5), $\delta\tilde{\mu}(0) = 0$), we can rewrite (2.4) and (2.6) as

$$U = \sqrt{\pi/2} \int_{-\infty}^{\infty} \tilde{\varphi}(p) |\tilde{\mu}(p)|^2 \, dp \tag{2.7}$$

and

$$\delta U = \sqrt{2\pi} \int_{-\infty}^{\infty} \tilde{\mu}(p)\tilde{\varphi}(p)\delta\tilde{\mu}(-p)dp + \sqrt{\pi/2} \int_{-\infty}^{\infty} \tilde{\varphi}(p) |\delta\tilde{\mu}(p)|^2 \, dp \tag{2.8}$$

Obviously, the equations (2.6), (2.8) can be used not only for the integrable density $\mu(x)$ but for any density $\mu(x)$ and any redistribution $\delta\mu(x)$ such that $|\delta U| < \infty$. In particular, for the states (2.3),

$$\delta U = \sqrt{\pi/2} \int_{-\infty}^{\infty} \tilde{\varphi}(p) |\delta\tilde{\mu}(p)|^2 \, dp . \tag{2.9}$$

If $\delta U > 0$ for any the redistribution (2.5), then the equilibrium state of the medium with the density $\mu(x)$ is stable.

If the medium is unbounded and

$$\mu(x) = \mu_0 + \sum_{k=1}^{\infty} \mu_k \cos(p_* kx + \tau_k)$$

is a periodic density with a period $L = 2\pi / p_*$, the total energy of the medium is infinite and cannot be written in the form (2.4). However, as shown in Appendix B, if the density is bounded continuous or piecewise continuous function, then the energy of the medium contained into one *L*-period interval is equal to

$$U_L = \sqrt{\pi/2}\, L \left( \mu_0^2 \tilde{\varphi}(0) + 1/2 \sum_{k=1}^{\infty} \mu_k^2 \tilde{\varphi}(p_* k) \right)$$

and

$$u \equiv \frac{U_L}{L} = \sqrt{\pi/2} \left( \mu_0^2 \tilde{\varphi}(0) + 1/2 \sum_{k=1}^{\infty} \mu_k^2 \tilde{\varphi}(p_* k) \right) \tag{2.10}$$

is a mean energy density. A stable periodic state is an equilibrium state with the lowest mean energy density. In the next sections, we analyze the stable states of mediums with different interaction potentials $\varphi(r)$.

## III. STABLE STATES OF MEDIUM IN THE CASE WHERE $\tilde{\varphi}(p) > 0$ FOR ALL $p$: HOMOGENEOUS “LIQUID”

Consider a homogeneous state of the unbounded medium with a constant density $\mu(x) = \mu_0$. This state is equilibrium (see Proposition 1). Moreover, for any redistribution (2.5) of the medium, the energy change (2.9) is positive because $\tilde{\varphi}(p) > 0$ for all $p$. This means that if $\tilde{\varphi}(p) > 0$ for all $p$, then only homogeneous states have a minimum possible energy and are stable states of the medium.

### A. Spreading of the bounded medium

It follows from the above that the bounded medium cannot be stable in the case $\tilde{\varphi}(p) > 0$ for all $p$. It spreads and tends to be homogeneous that have a minimal possible energy. For the Morse potentials, $\varphi(r) = A_1 \exp(-k_1 r) + A_2 \exp(-k_2 r)$, the spreading was previously numerically investigated by Leverentz, Topaz and Bernoff [17]. Their results are in full agreement with the general sign properties of the Fourier transformation of the Morse potential (see the number one potential from Table I labeled as “liquid”): the medium spread if, and only if, $A_1 k_1 + A_2 k_2 \geq 0$ and $A_1 k_2 + A_2 k_1 > 0$.

## IV. TRANSITIVE STATES OF MEDIUM: A “POINT” OF PHASE TRANSITION

We have shown that if $\tilde{\varphi}(p) > 0$ for all $p$, then a stable state of the unbounded medium is only a homogeneous “liquid”. If we deform the interaction potential $\varphi(r)$ such that $\tilde{\varphi}(p_*) = 0$ at some point $p_*$ ($p_* > 0$) and $\tilde{\varphi}(p) > 0$ as before for all other $p$ (see Fig. 1(b)), then by Proposition 1 we obtain new equilibrium states (2.3) with non-negative densities

$$\mu(x) = \mu_0 + \mu_* \cos(p_* x + \tau_*), \quad 0 \leq \mu_* \leq \mu_0, \; 0 \leq \tau_* < 2\pi, \; x \in (-\infty, \infty). \tag{4.1}$$

These densities are periodic with the period $L = 2\pi / p_*$. According to (2.10), the mean energy density of the medium is equal to

$$u = \sqrt{\pi/2} \left( \mu_0^2 \tilde{\varphi}(0) + \mu_*^2 \tilde{\varphi}(p_*)/2 \right) = \sqrt{\pi/2} \, \mu_0^2 \tilde{\varphi}(0)$$

and is independent on $\mu_*$. This means that all possible states (4.1) have the same energy. This energy is minimal possible: any redistribution (2.5) of the medium cannot decrease the energy of the medium, since $\tilde{\varphi}(p) > 0$ for all $p \neq p_*$ and $\tilde{\varphi}(p_*) = 0$ (see (2.9)). However, the states (4.1) with different $\mu_*$ are not absolutely stable because they can be globally transformed one to another. If we yet again slightly (infinitesimally small) deform the interaction potential $\varphi(r)$ such that $\tilde{\varphi}(p_*) = -\tilde{\varepsilon}$, where $\tilde{\varepsilon}$ is positive infinitesimally small, then we obtain

$$u = \sqrt{\pi/2}\left(\mu_0^2\tilde{\varphi}(0) + \mu_*^2\tilde{\varphi}(p_*)/2\right) = \sqrt{\pi/2}\left(\mu_0^2\tilde{\varphi}(0) - \mu_*^2\tilde{\varepsilon}/2\right).$$

We see that after the deformation, a minimal energy corresponds to a maximal value of $\mu_*$ in (4.1), $\mu_* = \mu_0$. We obtain a stable state with the density $\mu(x) = \mu_0 + \mu_0\cos(p_*x + \tau_*)$.

Summing the results of Sec. 2 and 3, we obtain the following transitive equilibrium states of the medium: for infinitesimally small $\tilde{\varepsilon} > 0$ and $p_* > \delta > 0$ (without loss of generality, we further take $\tau_* = 0$),

$$\tilde{\varphi}(p_*) = +\tilde{\varepsilon} \quad \Rightarrow \quad \mu(x) = \mu_0 \qquad \text{(a stable state)}, \tag{4.2}$$

$$\tilde{\varphi}(p_*) = 0 \quad \Rightarrow \quad \mu(x) = \mu_0 + \mu_*\cos(p_*x), \quad 0 \leq \mu_* \leq \mu_0, \tag{4.3}$$

$$\tilde{\varphi}(p_*) = -\tilde{\varepsilon} \quad \Rightarrow \quad \mu(x) = \mu_0 + \mu_0\cos(p_*x) \quad \text{(a stable state)} \tag{4.4}$$

(see Fig. 1). We see that the density $\mu(x)$ is changed discontinuously when the sign of $\tilde{\varphi}(p_*)$ is changed. This means that $\tilde{\varphi}(p_*) = 0$ is a “point” of the first-order phase transition of the medium (see the potentials 2, 5, 6 and 7 in Table I): even slight variations of the potential $\varphi(r)$, which change the sign of $\tilde{\varphi}(p_*)$, trigger the phase transition in the medium. In the next section, we show that a further decrease of the value $\tilde{\varphi}(p_*)$ leads to a crystallization of the medium as it is shown in Fig. 1(c).

For $p_* \approx 0$, we take $\tau_* = \pi/2$ and obtain: for infinitesimally small $\tilde{\varepsilon} > 0$,

$$\tilde{\varphi}(p_*) = +\tilde{\varepsilon} \quad \Rightarrow \quad \mu(x) = \mu_0 \qquad \text{(a stable state)}, \tag{4.5}$$

$$\tilde{\varphi}(p_*) = 0 \quad \Rightarrow \quad \mu(x) = \mu_0 + \mu_*\sin(p_*x), \quad 0 \leq \mu_* \leq \mu_0, \tag{4.6}$$

$$\tilde{\varphi}(p_*) = -\tilde{\varepsilon} \quad \Rightarrow \quad \mu(x) = \mu_0 + \mu_0\sin(p_*x) \quad \text{(a stable state)} \tag{4.7}$$

We see that if the value $p_*$ tends to zero and the period $L = 2\pi/p_*$ - the correlation length of a system - tends to infinity, then for any finite $x$, the value of $\sin(p_*x)$ tends to zero and there are no jumps of density $\mu(x)$ when the sign of $\tilde{\varphi}(p_*)$ is changed. In this case, $\tilde{\varphi}(p_*) = 0$ is a “point” of the second-order phase transition of medium (see the potentials 1, 2, 3, 4 and 6 in Table I).

## V. STABLE STATES OF MEDIUM IN THE CASE WHERE $\tilde{\varphi}(p) < 0$ ONLY FOR $p$ FROM SOME BOUNDED SET: CRYSTALLIZATION

We have shown above that the state (4.4) has the minimal energy near the “point” of a phase transition of the unbounded medium when $\tilde{\varphi}(p_*) = -\tilde{\varepsilon} \approx -0$ ($p_* > 0$). Let's continue to deform the interaction potential $\varphi(r)$ and to decrease the value $\tilde{\varphi}(p_*)$ such that $\tilde{\varphi}(p) < 0$ for all $p$ from some neighborhood of the point $p_*$ (see Fig. 1(c)). After this deformation, the density (4.4) and any other solutions (2.3) of Eq. (2.2) are unstable states of the medium because we can redistribute the medium such that the energy change (2.10) will be negative (for example, if we replace $\mu(x)$ (4.4) with $\mu(x) = \mu_0 + (\mu_0 + \delta\mu)\cos p_* x + \delta\mu \cos 2p_* x$, then, for sufficiently small $\delta\mu > 0$, the change of the mean energy density (2.10), $\delta u = \sqrt{\pi/2}\left[(2\mu_0\delta\mu + \delta\mu^2)\tilde{\varphi}(p_*) + \delta\mu^2\tilde{\varphi}(2p_*)\right]/2$, will be negative). Our numerical calculations using the dynamical equation (1.5) with different potentials listed in Table I show (see Subsection B) that, in the considered case, the unbounded medium tends to be crystal, as it is shown in Fig. 1(c). In the next section, we obtain analytical solution of Eq. (2.1) for stable crystal states of the medium for a fairly wide class of potentials.

### A. Crystal states of the unbounded medium: analytical results

For potentials $\varphi(r)$, $r \geq 0$, belong to the class (1.5), $\tilde{\varphi}(p) = -\sqrt{2/\pi}\,\varphi'(0)/p^2 + O(1/p^3)$ for large $|p|$ (here $O$ is the big “O” notation). In addition, if $\int_0^\infty |\varphi''''(r)|\,dr < \infty$, then $\tilde{\varphi}(p) = -\sqrt{2/\pi}\,\varphi'(0)/p^2 + O(1/p^4)$ for all large $p$ (see, for example, the potentials from Table I). If $\varphi'(0) \neq 0$, then $\tilde{\varphi}(p) \approx -\sqrt{2/\pi}\,\varphi'(0)/p^2$ for sufficiently large $p$, and if $\varphi'(0) < 0$, then $\tilde{\varphi}(p) > 0$ for all sufficiently large $p$. In this section, we study the unbounded medium with the model potential $\varphi(r)$ such that $\tilde{\varphi}(p) = \alpha/p^2$ ($\alpha > 0$) for all large $p$. We consider that $\tilde{\varphi}(p) < 0$ for all $p$ from some neighborhood of the point $p_*$ and find stable states of the medium as a further deformation of the event periodical state (4.4) with the period $L \equiv 2\pi/p_*$, and write the desired density in form of event Fourier series

$$\mu(x) = \mu_0 + \sum_{k=1}^{\infty} \mu_k \cos(p_* kx), \tag{5.1}$$

where $\mu_0$ is a mean density of the medium. We suppose that $\mu(x)$ is a bounded continuous or piecewise continuous function.

**Proposition 2.** *If* $\tilde{\varphi}(p_*) < 0$ *and* $\tilde{\varphi}(p) = \alpha/p^2$ *(*$\alpha > 0$*) for all* $p \geq 2p_*$ *then*

$$\mu(x) = \begin{cases} \mu_0 + \mu_0 \dfrac{\Delta}{\sin \Delta} \cos(p_* x), & p_* x \in \Omega_\Delta \\ 0 & , \; p_* x \notin \Omega_\Delta \end{cases} \tag{5.2}$$

*is an equilibrium crystal density* (see Fig.1(c))*. Here*

$$\Omega_\Delta = \bigcup_{k=-\infty}^{\infty} (-\pi + \Delta + 2\pi k, \pi - \Delta + 2\pi k)$$

*is an infinite periodic set of spatially isolated intervals with the gaps of the length* $2\Delta$*,* $\Delta$ *is a solution of the equation*

$$\Delta + \frac{1}{2} \sin 2\Delta - 2 \frac{\sin^2 \Delta}{\Delta} = \frac{\varepsilon}{1 + \varepsilon} \pi, \quad \varepsilon = -\tilde{\varphi}(p_*) \frac{p_*^2}{\alpha}$$

(see the proof in Appendix C).

The medium with the density (5.2) is an infinite periodic set of spatially isolated material fragments with masses of $m = \mu_0 L = \mu_0 2\pi / p_*$; $d = 2\Delta / p_*$ is a gap between the fragments; $\Delta\mu = \mu_0 \left(1 - \Delta \cos(\Delta) / \sin(\Delta)\right)$ is a density jump at the boundary of the fragments (see Fig. 1(c)). For small $\varepsilon > 0$,

$$\Delta = \sqrt[5]{\frac{45\pi}{2} \varepsilon} = \sqrt[5]{-\frac{45\pi}{2\alpha} p_*^2 \tilde{\varphi}(p_*)}, \quad \Delta\mu = \frac{\mu_0 \Delta^2}{3}. \tag{5.3}$$

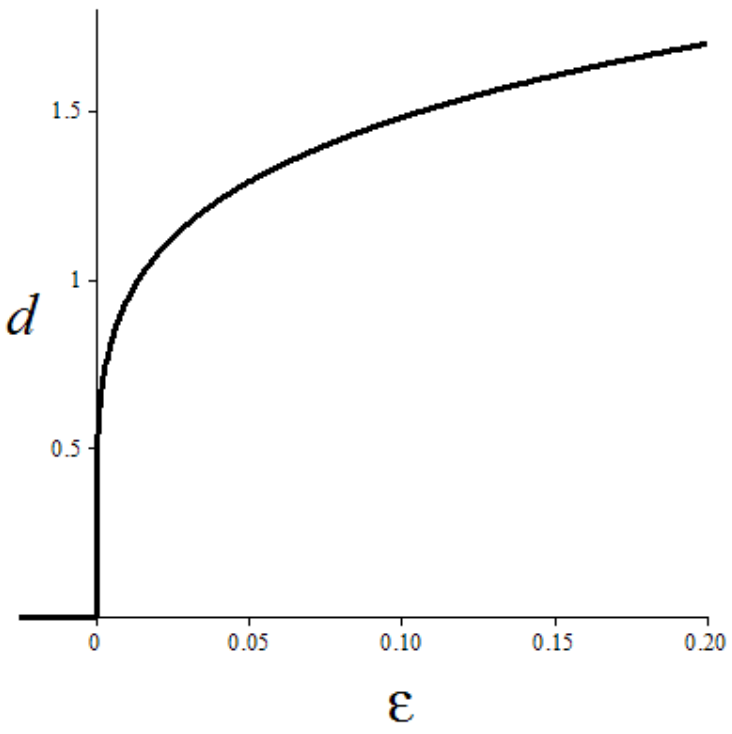

FIG. 2. Near the point of phase transition ($\varepsilon \approx 0$), the change of a gap $d$ between spatially isolated material fragments of the crystal medium is like a jump.

If $\tilde{\varphi}(p_*)$ tends to zero, then $\varepsilon$ and $\Delta$ tend to zero too, and the crystal density (5.2) tends to (4.4) (see also Fig.1(b),(c)). If $\tilde{\varphi}(p_*) \approx 0$, then even slight variations of the potential $\varphi(r)$, which change the sign of $\tilde{\varphi}(p_*)$, trigger a liquid-crystal (first-order) phase transformation (4.2)-(4.3)-(4.4)-(5.2); the change of the gap $d$ (and the density jump $\Delta\mu$) is like a jump (see Fig. 2).

The mean energy density (2.10) for the crystal state (5.2) can be rewritten in the form

$$u = \sqrt{\pi/2}\ \mu_0^2 \tilde{\varphi}(0) + \sqrt{\pi/8}\, \tilde{\varphi}(p_*) \left( \mu_1^2 - \varepsilon^{-1} \sum_{k=2}^{\infty} \mu_k^2 / k^2 \right), \tag{5.4}$$

where

$$\mu_k = \frac{p_*}{\pi} \int_{-\pi/p_*}^{\pi/p_*} \mu(x) \cos(k p_* x) dx = \frac{1}{\pi} \int_{-\pi+\Delta}^{\pi-\Delta} \left( \mu_0 + \mu_0 \frac{\Delta}{\sin \Delta} \cos(z) \right) \cos(kz) dz, \quad k \geq 1,$$

or

$$\mu_1 = \mu_0 \frac{\Delta}{(1+\varepsilon) \sin \Delta},$$

$$\mu_k = \mu_0 \frac{(-1)^{k+1}}{\pi} \left( \frac{2 \sin k\Delta}{k} - \frac{\Delta}{\sin \Delta} \left( \frac{\sin((k+1)\Delta)}{k+1} + \frac{\sin((k-1)\Delta)}{k-1} \right) \right), \; k \geq 2.$$

The first term in (5.4) is an energy density of homogeneous (“liquid”) state of the medium. The second term in (5.4) is negative. This is a specific crystallization energy. For small $\varepsilon$ (and $\Delta$), using (5.3), we obtain

$$u = \sqrt{\pi/2}\, \mu_0^2 \tilde{\varphi}(0) + u_{\text{cryst}}, \qquad u_{\text{cryst}} = \sqrt{\pi/8}\, \mu_0^2\, \tilde{\varphi}(p_*) \left( 1 + 5\Delta^2/21 + O(\Delta^4) \right) \tag{5.5}$$

## B. Crystal states and a crystallization of the unbounded medium: numerical results

The phase transformations of the medium over time $t$ are described by the dynamic equation (1.4). The stable states of the medium (that are solutions of Eq. (2.1)) can be obtained as asymptotic solutions of this equation as $t \to \infty$. We have studied the evolution over time of the medium density $\mu(x,t)$ from the initial density

$$\mu(x,0) = \begin{cases} \mu_0 + \rho(x), & x \in (-\delta, \delta) \\ \mu_0, & x \notin (-\delta, \delta) \end{cases}, \tag{5.6}$$

corresponding to a homogeneous “liquid” with the constant density $\mu_0$, which contains some spatially small defect $\rho(x)$ with radius of $\delta$; this defect acts as a crystallization nucleus. For the initial density (5.6), the equation (1.4) can be significantly simplified by using the following facts: 1) for any potential from the class (1.5), $\varphi(r) \to 0$ as $r \to \infty$, 2) for any $N > \delta$, there exists the time $t_N$ such that $\mu(x,t) = \mu_0$ for $|x| \geq N$ and $t \leq t_N$. Using these facts, we obtain

$$\frac{\partial}{\partial t}\mu(x,t) = \frac{\partial}{\partial x}\mu(x,t)\int\limits_{-N}^{N}\varphi'_x(|x-y|)\left(\mu(y,t)-\mu_0\right)dy, \;\; x \in [-N,N], \;\; t \leq t_N.$$

For a sufficiently small time step $\Delta t$, we can rewrite this integro-differential equation in the “step by step” form

$$\mu(x,t+\Delta t) \approx \left| \mu(x,t) + \Delta t\frac{\partial}{\partial x}\mu(x,t)\int\limits_{-N}^{N}\varphi'_x(|x-y|)\left(\mu(y,t)-\mu_0\right)dy \right|, \quad x \in [-N,N], \quad (5.7)$$

and use (5.7), (5.6) for $t = 0, \Delta t, 2\Delta t, \ldots$ while $\mu(-N,t) = \mu(N,t) = \mu_0$.

Using the equation (5.7), we have investigated the dynamics of the medium from the initial state (5.6) for different interaction potentials from Table I. We have obtained the following result: *the equation describes the crystallization process* (see Fig. 3) *if, and only if,* $\tilde{\varphi}(p) < 0$ *only for* $p$ *from some bounded set* (see the potentials from Table I that are labeled as “crystal”). The smaller the initial defect, the more regular the crystal. However, the very small initial defects do not act as crystallization nucleus and dissipate over time (this result is in agreement with classical nucleation theory [35, 36]).

Note that Eq. (5.7) is very sensitive to the value of the step $\Delta t$. If for some $\Delta t$ the equation (5.7) does not describe the crystallization process, then it is necessary to reduce the step $\Delta t$.

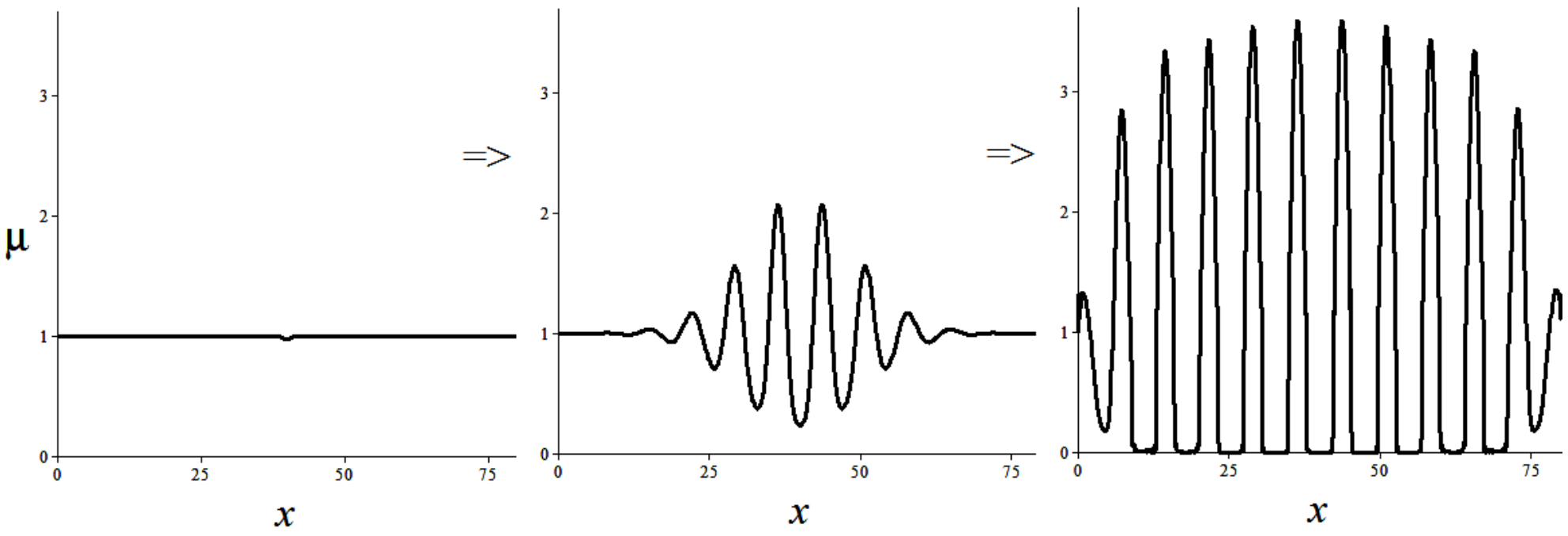

FIG. 3 The medium with the potential number 5 (“crystal”: $a$=1, $b$=2, $c$=0.7, $d$=1) from Table I: the crystallization from a small initial defect over time.

## C. Stabile states of the bounded medium: numerical results

If $\mu_0 = 0$ in (5.6), the equation (5.7) describes the evolution of the bounded medium with the initial density

$$\mu(x,0) = \begin{cases} \rho(x), & x \in (-\delta, \delta) \\ 0\ , & x \notin (-\delta, \delta) \end{cases}. \tag{5.8}$$

Using this equation, for the medium with the potentials from Table I, we have obtained the following result: *if, and only if,* $\tilde{\varphi}(p) < 0$ *only for* $p$ *from some bounded set* (see the potentials from Table I that are labeled as “crystal”), *the bounded medium evolves over time from any spatially bounded state* (5.8) *to a stable spatially bounded finish state* (see Fig. 4).

For the Morse potentials, $\varphi(r) = A_1 \exp(-k_1 r) + A_2 \exp(-k_2 r)$, the stabilization was previously numerically investigated by Leverentz, Topaz and Bernoff [17]. Their results are in full agreement with the general sign properties of the Fourier transformation of the Morse potential (see the number one potential from Table I labeled as “crystal”): the medium may be in stable states if, and only if, $A_1 k_1 + A_2 k_2 > 0$ and $A_1 k_2 + A_2 k_1 < 0$.

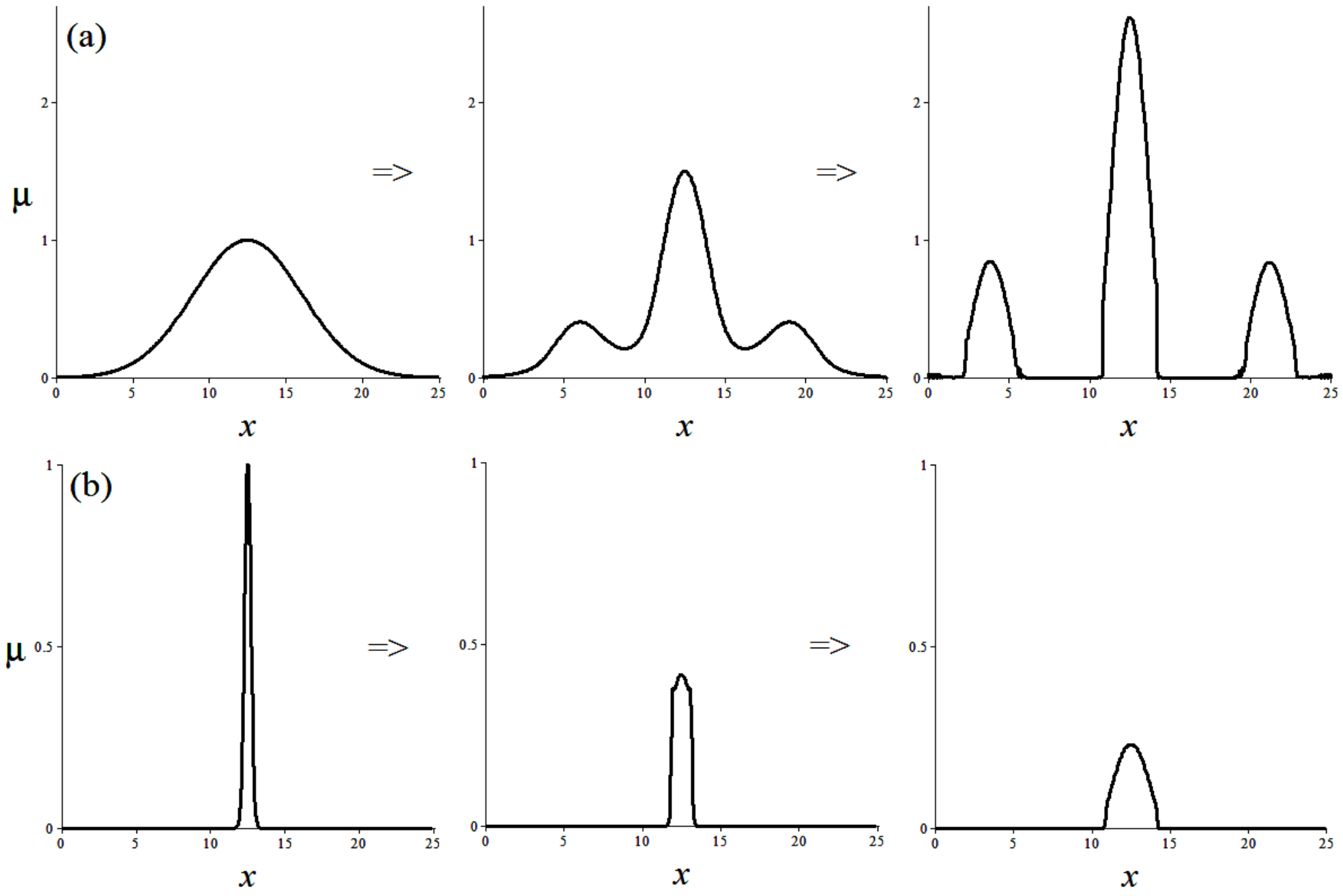

FIG. 4 The medium with the potential number 5 (“crystal”: $a$=1, $b$=2, $c$=0.7, $d$=1) from Table I: the evolution from two initial states (a) and (b) to the stable finish states

## D. On strength and elastic properties of crystal states

Let $\tilde{\varphi}(p)$ satisfies to Proposition 2 and let $(p_{\min}, p_{\max})$ be the interval such that $\tilde{\varphi}(p_*) < 0$ for all $p_* \in (p_{\min}, p_{\max})$ and $\tilde{\varphi}(p_*) \geq 0$ for $p_* \notin (p_{\min}, p_{\max})$ (see Fig. 1(c)). For any $p_* \in (p_{\min}, p_{\max})$, there exists the equilibrium crystal state (5.2). However, only one of the state, corresponding to some value $p_* = p_*^{\min}$, has minimal mean energy density (5.5) that is equal to $u(p_*^{\min})$ and $u'(p_*^{\min}) = 0$. For $\Delta << 1$, by (5.5) we obtain $u'(p_*^{\min}) \approx \sqrt{\pi/8}\, \mu_0^2 \cdot \tilde{\varphi}'(p_*^{\min}) = 0$: the minimum point $p_*^{\min}$ of $u$ is close to the minimum point of the function $\tilde{\varphi}(p)$. The question arises: why other crystal states with $p_* \in (p_{\min}, p_{\max})$, $p_* \neq p_*^{\min}$, are also equilibrium?

Let $\mu(x)$ be the equilibrium crystal density with the period $L^{\min} \equiv 2\pi / p_*^{\min}$ corresponding to the minimal mean energy density $u(p_*^{\min})$. Such crystal state is a set of spatially isolated material fragments with masses of $m = \mu_0 L^{\min}$ (see Fig. 1(c)). If we compress or stretch the media as a whole, then the period is changed, and we obtain a new equilibrium crystal state with the new period $L = 2\pi / p_*$. Its mean energy density $u$ is more than the minimal mean energy density $u(p_*^{\min})$. We can compress or stretch the media while $p_{\min} < p_* < p_{\max}$. However, if $p_*$ achieves one of the critical values $p_{\max}$ or $p_{\min}$ then we obtain $\tilde{\varphi}(p_*) = 0$ and $\Delta = 0$ (see (5.3)), and then spatially isolated material fragments contact. After that the matter gets the opportunity to decrease the energy by configuration changes. The crystal state is destroyed. and, in an ideal case, tends to transform into the new crystal state with the period $L^{\min}$ corresponding to the minimal mean energy density.

It can be shown that before the destruction, large domains of the medium (the length is much more than the period $L$) behave like an elastic substance with the elastic modulus

$$E = \sqrt{2\pi}\, \mu_0^2\, \tilde{\varphi}(0). \tag{5.9}$$

Crystal mediums can be normal substances with positive elastic modulus (see the items 2,5,6, and 7 of Table I) or substances with negative elastic modulus (see the items 1-4, and 6 of Table I). All liquid mediums are normal substances with positive elastic modulus.

## VI. STATES OF MEDIUM IN THE CASE WHERE $\tilde{\varphi}(p) < 0$ FOR ALL $p$ FROM SOME UNBOUNDED SET: INSTABILITY AND CONDENSATION

We have analyzed equilibrium states of the medium in the case where $\tilde{\varphi}(p) > 0$ for all $p$ and in the case where $\tilde{\varphi}(p) < 0$ only for $p$ from some bounded set. A general theoretical analysis of states of the medium in the remaining case where $\tilde{\varphi}(p) < 0$ for all $p$ from some unbounded set is difficult. We were able to obtain only the following result.

**Proposition 3.** *Let* $\varphi(r)$ *be an interaction potential. If* $\tilde{\varphi}(p)$ *is negative for all* $p$*, then the medium is unstable. The energy of the medium with total mass* $m$ *converges to the minimum value of* $m^2\varphi(0)/2$ *if the medium is condensed into a point mass, that is, its density* $\mu(x,t)$ *tends to the “point mass” density* $m\delta(x - x_0)$ *concentrated in some point* $x_0$ (see the proof in Appendix D).

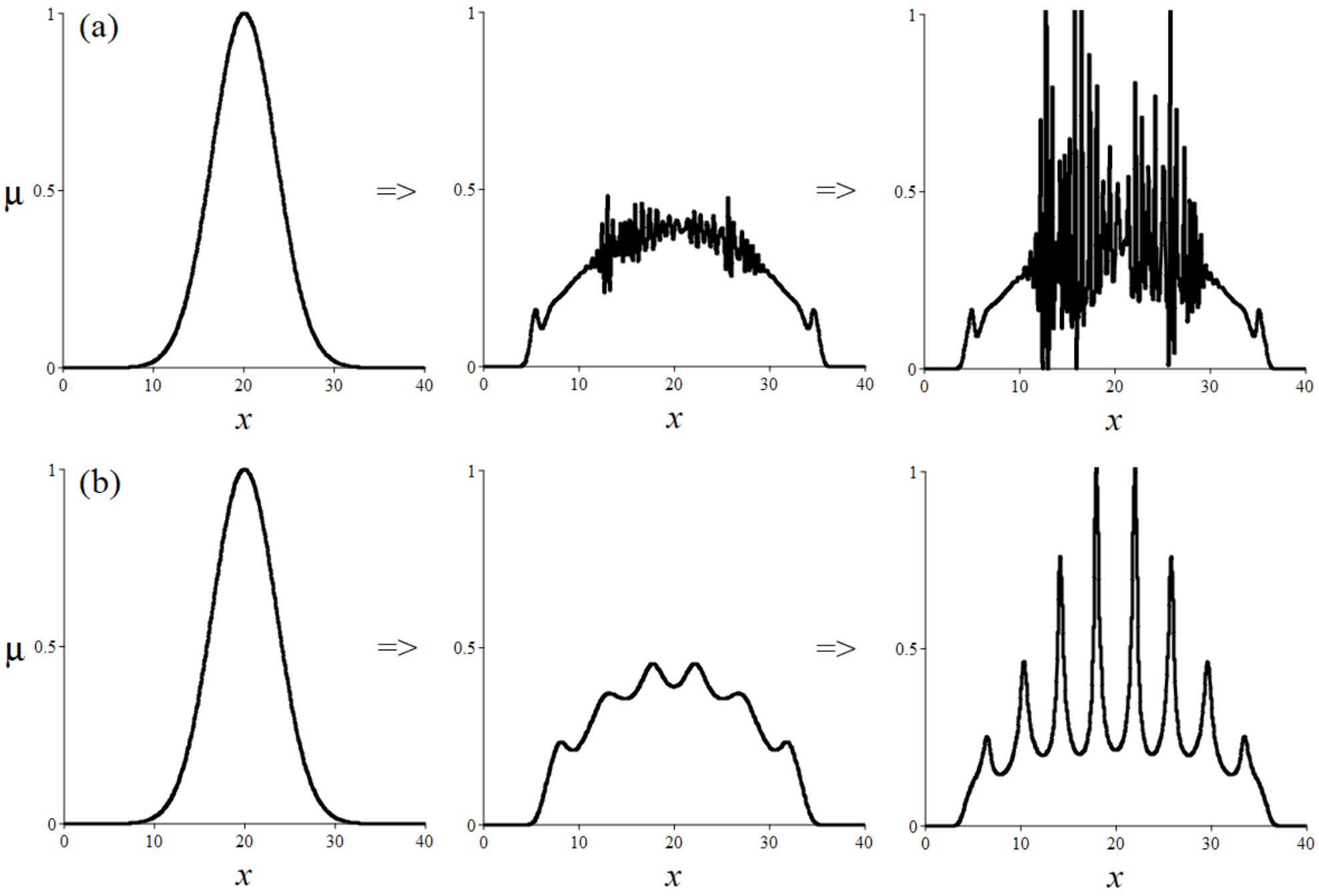

FIG. 5 The initial stage of collapse of the bounded unstable medium (a) with the potential number 1 (“unstable”: $A_1 = 3$, $A_2 = -2$, $k_1 = 1$, $k_2 = 2$) and (b) with the potential number 7 (“unstable”: $a = 1$, $b = 0.2$, $r_0 = 4$) from Table I over time.

For general analysis, we have used the equation (5.7) with the initial density (5.6) and (5.8). We have investigated the dynamics of the medium for different interaction potentials from Table I and have obtained the following result: *the medium is unstable and tends to be condensed into point fragments* (see Fig. 5) *if, and only if,* $\tilde{\varphi}(p) < 0$ *for all* $p$ *from some unbounded set* (see the potentials from Table I that are labeled as “unstable”). For the Morse potentials, $\varphi(r) = A_1 \exp(-k_1 r) + A_2 \exp(-k_2 r)$, the instability was numerically investigate by Leverentz, Topaz and Bernoff in [17]. Their numerical results are in full agreement with the general sign properties of the Fourier transformation of the Morse potential (see the number one potential from Table I): the medium is unstable if, and only if, $A_1 k_1 + A_2 k_2 < 0$ or $A_1 k_1 + A_2 k_2 = 0$, $A_1 k_2 + A_2 k_1 < 0$.

## VII. POTENTIALS AND SOME CHARACTERISTICS OF MEDIUMS

We have analyzed some realistic potentials belonging to class (1.5). The results are presented in Table I. The last column contains information about the medium. “Point of first order transition” correspond to the transition (4.2)-(4.3)-(4.4). “Point of second order transition” corresponds to the transition (4.5)-(4.6)-(4.7). In general, the following is true:

**Proposition 4.** *Let* $\varphi(r)$ *be an interaction potential from class* (1.5). *If* $\varphi'(0) > 0$ *then* $\tilde{\varphi}(p) < 0$ *for all* $p$ *from an unbounded set; the medium is unstable. If* $\varphi'(0) < 0$ *then* $\tilde{\varphi}(p) > 0$ *for all* $p$ *or* $\tilde{\varphi}(p) \leq 0$ *only for* $p$ *from a bounded set; the stable states of the unbounded medium is homogeneous or crystal.*

Some potentials $\varphi(r)$ with $\varphi'(0) \neq 0$ are analyzed in more details in the items 1, 2, 4, 5 and 7 of Table I. The potentials listed in the items 3 and 6, and their generalizations

$$\varphi(r) = \sum_{k=1}^{n} \frac{d_k}{(r^2 + \varepsilon)^k}, \quad r \geq 0, \quad \varepsilon > 0, \tag{7.1}$$

and the potentials

$$\varphi(r) = \sum_{k=1}^{n} d_k \exp(-c_k r^2), \quad r \geq 0, \quad c_n > ... > c_2 > c_1 > 0 \tag{7.2}$$

where $d_1, d_2, ..., d_n$ are real numbers, $n < \infty$, also belong to class (1.5), but $\varphi'(0) = 0$. For them, the following is true.

**Proposition 5.** *Let $\varphi(r)$ be an interaction potential from the subclass* (7.1) *or* (7.2). *If $d_n < 0$ then $\tilde{\varphi}(p) < 0$ for all $p$ from an unbounded set; the medium is unstable. If $d_n > 0$ then $\tilde{\varphi}(p) > 0$ for all $p$ or $\tilde{\varphi}(p) \leq 0$ only for $p$ from a bounded set; the stable state of the unbounded medium is homogeneous or crystal.*

TABLE I. Some potentials $\varphi(r)$ and the sign characteristics of their Fourier transformations $\tilde{\varphi}(p)$.

| | $\varphi(r),\ \ r \in [0, \infty)$ | $\tilde{\varphi}(p),\ \ p \in [0, \infty)$ | Medium |
|---|---|---|---|
| 1 | $\varphi(r) = A_1 \exp(-k_1 r) + A_2 \exp(-k_2 r),$ $k_{1,2} > 0$ | $\tilde{\varphi}(p) = \frac{1}{\sqrt{2\pi}} \left( \frac{A_1 k_1}{k_1^2 + p^2} + \frac{A_2 k_2}{k_2^2 + p^2} \right)$ | $E$ - elastic modulus (5.9) |
| | $A_1 k_1 + A_2 k_2 \geq 0$, $A_1 k_2 + A_2 k_1 > 0$ | $\tilde{\varphi}(p) > 0$ for all $p$ | Liquid, $E > 0$ |
| | $A_1 k_1 + A_2 k_2 > 0$, $A_1 k_2 + A_2 k_1 = 0$ | $\tilde{\varphi}(p) \geq 0$, $\tilde{\varphi}(p) = 0$ if and only if $p = 0$ | Point of second order transition |
| | $A_1 k_1 + A_2 k_2 > 0$, $A_1 k_2 + A_2 k_1 < 0$ | $\tilde{\varphi}(p) < 0$ only for $p$ from a bounded set | Crystal, $E < 0$ |
| | $A_1 k_1 + A_2 k_2 = 0$, $A_1 k_2 + A_2 k_1 < 0$ or $A_1 k_1 + A_2 k_2 < 0$ | $\tilde{\varphi}(p) < 0$ for all $p$ from an unbounded set | Unstable |
| 2 | $\varphi(r) = A_1 \exp(-k_1 r) + A_2 \exp(-k_2 r) +$ $+ A_3 \exp(-k_3 r)$, $k_{1,2,3} \geq 0$ , | $\tilde{\varphi}(p) = \frac{1}{\sqrt{2\pi}} \left( \frac{A_1 k_1}{k_1^2 + p^2} + \frac{A_2 k_2}{k_2^2 + p^2} + \frac{A_3 k_3}{k_3^2 + p^2} \right)$ | |
| | $a = A_1 k_1 + A_2 k_2 + A_3 k_3$, $c = A_1 k_1 k_2^2 k_3^2 + A_2 k_2 k_1^2 k_3^2 + A_3 k_3 k_1^2 k_2^2$ | $b = A_1 k_1 (k_1^2 + k_3^2) + A_2 k_2 (k_2^2 + k_3^2) +$ $+ A_3 k_3 (k_1^2 + k_2^2)$, $D = b^2 - 4ac$ | |
| | $a > 0$, $D < 0$ | $\tilde{\varphi}(p) > 0$ for all $p$ | Liquid, $E > 0$ |
| | $a > 0$, $D = 0$, $b < 0$ | $\tilde{\varphi}(p) \geq 0$, $\tilde{\varphi}(p) = 0$ only if $p = \sqrt{-b/2a}$ | Point of first order transition |
| | $a > 0$, $D > 0$, $\sqrt{D} < -b$ | $\tilde{\varphi}(p) < 0$ only for $p$ from a bounded set | Crystal, $E > 0$ |
| | $a > 0$, $D \geq 0$, $\sqrt{D} < b$ | $\tilde{\varphi}(p) > 0$ for all $p$ | Liquid, $E > 0$ |
| | $a > 0$, $D \geq 0$, $\sqrt{D} = b$ | $\tilde{\varphi}(p) \geq 0$, $\tilde{\varphi}(p) = 0$ if and only if $p = 0$ | Point of second order transition |
| | $a > 0$, $D > 0$, $\sqrt{D} > \lvert b \rvert$, | $\tilde{\varphi}(p) < 0$ only for $p$ from a bounded set | Crystal, $E < 0$ |
| | $a < 0$ or $a = 0$, $b < 0$ | $\tilde{\varphi}(p) < 0$ for all $p$ from an unbounded set | Unstable |
| 3 | $\varphi(r) = A_1 \exp(-k_1 r^2) +$ $+ A_2 \exp(-k_2 r^2),$ $k_2 > k_1 > 0$ | $\tilde{\varphi}(p) = \frac{A_1}{\sqrt{2k_1}} \exp\left(-p^2/4k_1\right) + \frac{A_2}{\sqrt{2k_2}} \exp\left(-p^2/4k_2\right)$ | |
| | $A_2 > 0$, $A_1 \sqrt{k_2} + A_2 \sqrt{k_1} > 0$ | $\tilde{\varphi}(p) > 0$ for all $p$ | Liquid, $E > 0$ |
| | $A_2 > 0$, $A_1 \sqrt{k_2} + A_2 \sqrt{k_1} = 0$ | $\tilde{\varphi}(p) \geq 0$, $\tilde{\varphi}(p) = 0$ if and only if $p = 0$ | Point of second order transition |
| | $A_2 > 0$, $A_1 \sqrt{k_2} + A_2 \sqrt{k_1} < 0$ | $\tilde{\varphi}(p) < 0$ only for $p$ from a bounded set | Crystal, $E < 0$ |
| | $A_2 < 0$ or $A_2 = 0$, $A_1 < 0$ | $\tilde{\varphi}(p) < 0$ for all $p$ from an unbounded set | Unstable |
| 4 | $\varphi(r) = a(b-r)\exp(-cr)$, $b,c>0$ | $\tilde{\varphi}(p) = a\,\frac{(bc-1)c^2+(bc+1)p^2}{(c^2+p^2)^2}\sqrt{2/\pi}$ | |
| | $a>0$, $bc>1$ | $\tilde{\varphi}(p)>0$ for all $p$ | Liquid, $E>0$ |
| | $a>0$, $bc=1$ | $\tilde{\varphi}(p)\geq 0$, $\tilde{\varphi}(p)=0$ if and only if $p=0$ | Point of second order transition |
| | $a>0$, $bc<1$ | $\tilde{\varphi}(p)<0$ only for $p$ from a bounded set | Crystal, $E<0$ |
| | $a<0$ | $\tilde{\varphi}(p)<0$ for all $p$ from an unbounded set | Unstable |
| 5 | $\varphi(r) = a(r^2-br+c)\exp(-dr)$,<br>$b,c,d>0$,<br>$D=(1-bd)^2+8(1-cd^2)$ | $\tilde{\varphi}(p) = \frac{a\sqrt{2/\pi}}{(c^2+p^2)^3}\cdot[(cd+b)p^4 +$<br>$+(2cd^3-6d)p^2+d^3(cd^2+bd+2)]$ | |
| | $a>0$, $D<0$ or $\sqrt{D}<cd^2-3$ | $\tilde{\varphi}(p)>0$ for all $p$ | Liquid, $E>0$ |
| | $a>0$, $D=0$ and $cd^2-3<0$ | $\tilde{\varphi}(p)\geq 0$, $\tilde{\varphi}(p)=0$ only if $p=\sqrt{\frac{3d-cd^3}{b+cd}}$ | Point of first order transition |
| | $a>0$, $D>0$ and $\sqrt{D}>cd^2-3$ | $\tilde{\varphi}(p)<0$ only for $p$ from a bounded set | Crystal, $E>0$ |
| | $a<0$ | $\tilde{\varphi}(p)<0$ for all $p$ from an unbounded set | Unstable |
| 6 | $\varphi(r)=\frac{a}{r^2+\varepsilon}+\frac{b}{(r^2+\varepsilon)^2}+\frac{c}{(r^2+\varepsilon)^3}$,<br>$D=16(b^2-2ac)\varepsilon^2+8bc\varepsilon-3c^2$,<br>$E=4b\varepsilon+3c$, $c\neq 0$, $\varepsilon>0$ | $\tilde{\varphi}(p)=\sqrt{\frac{\pi}{2}}\,\frac{\exp(-\varepsilon^{1/2}p)}{8\varepsilon^{5/2}}\cdot[8a\varepsilon^2 +$<br>$+4b(\varepsilon^{3/2}p+\varepsilon)+c(\varepsilon p^2+3\varepsilon^{1/2}p+3)]$ | |
| | $c>0$, ($D<0$ or $D>0$, $\sqrt{D}\leq E$) | $\tilde{\varphi}(p)>0$ for all $p$ | Liquid, $E>0$ |
| | $c>0$, $D=0$, $E<0$ | $\tilde{\varphi}(p)\geq 0$, $\tilde{\varphi}(p)=0$ only if $p=\frac{-E}{2c\varepsilon^{1/2}}$ | Point of first order transition |
| | $c>0$, $D>0$, $\sqrt{D}>E$ | $\tilde{\varphi}(p)<0$ only for $p$ from a bounded set | Crystal, $E>0$ |
| | $c<0$ | $\tilde{\varphi}(p)<0$ for all $p$ from an unbounded set | Unstable |
| | $c=0$, $b>0$, $b>-2a\varepsilon$ | $\tilde{\varphi}(p)>0$ for all $p$ | Liquid, $E>0$ |
| | $c=0$, $b>0$, $b=-2a\varepsilon$ | $\tilde{\varphi}(p)\geq 0$, $\tilde{\varphi}(p)=0$ if and only if $p=0$ | Point of second order transition |
| | $c=0$, $b>0$, $b<-2a\varepsilon$ | $\tilde{\varphi}(p)<0$ only for $p$ from a bounded set | Crystal, $E<0$ |
| | $c=0$, $b<0$ | $\tilde{\varphi}(p)<0$ for all $p$ from an unbounded set | Unstable |
| 7 | $\varphi(r)=\begin{cases} a(r-r_0)^2+b(r-r_0)^3, & r\leq r_0 \\ 0, & r>r_0 \end{cases}$ | $\tilde{\varphi}(p)=\sqrt{2/\pi}\,[2ar_0-3br_0^2 -$<br>$-(2a/p)\sin(pr_0)+(6b/p^2)(1-\cos(pr_0))]/p^2$ | |
| | $a>0$, $br_0<0.597a$ | $\tilde{\varphi}(p)>0$ for all $p$ | Liquid, $E>0$ |
| | $a>0$, $br_0\approx 0.597a$ | $\tilde{\varphi}(p)\geq 0$, $\tilde{\varphi}(p)=0$ only if $p\approx 7.54/r_0$ | Point of first order transition |
| | $a>0$, $0.597a<br_0<2a/3$ | $\tilde{\varphi}(p)<0$ only for $p$ from a bounded set | Crystal, $E>0$ |
| | $br_0>2a/3$ | $\tilde{\varphi}(p)<0$ for all $p$ from an unbounded set | Unstable |

# VIII. CONCLUTION

We have investigated the phase states and the first-order and second-order phase transitions in one-dimensional nonlocal continuous mediums. We have shown that the properties of the medium depend substantially on the sign properties of the Fourier transformation $\tilde{\varphi}(p)$ of the potential $\varphi(r)$ that determine the interaction between the elements of medium. Namely, we have shown that three essentially different types of mediums correspond to the three types of functions $\tilde{\varphi}(p)$: (a) $\tilde{\varphi}(p) > 0$ for all $p$, (b) $\tilde{\varphi}(p) < 0$ only for $p$ from some bounded set, and (c) $\tilde{\varphi}(p) < 0$ for all $p$ from some unbounded set. The medium of the type (a) is similar to a gas or a liquid with a small surface tension: it tends to be homogeneous. The medium of the type (b) is similar to a crystalline solid: it tends to be crystal. The medium of the type (c) is similar to a supercooled gas: it is unstable and tends to be condensed in point fragments.

We have investigated phase transitions from the medium (a) to the medium (b) and have shown that if $p_*$ is a single local minimum point of the function $\tilde{\varphi}(p)$ and $\tilde{\varphi}(p_*) \approx 0$, then even slight variations of the potential $\varphi(r)$, which change the sign of $\tilde{\varphi}(p_*)$, trigger the phase transition. If $p_* > 0$, then it is a first order phase transition. If $p_* = 0$, then it is a second order phase transition with the diverging correlation length.

Inasmuch as a nonlocal continuous medium can be seen as a many particles limit of discrete systems where particles interact through an interaction potential $\varphi(r)$, these patterns may remain in force for discrete many-particles systems.

## APPENDIX A: THE PROOF OF PROPOSITION 1

We rewrite the function (2.3) in the form

$$\mu(x) = \sum_{k=-n}^{n} c_k \exp(ip_k x), \quad x \in (-\infty, \infty).$$

where $p_0 = 0$, $p_{-k} = -p_k$, and $\{p_k\}_{k=1}^{n}$ is a set of positive roots of the Fourier transformation $\tilde{\varphi}(p)$ (1.6), that is, $\tilde{\varphi}(p_k) = 0$ and $\tilde{\varphi}(p_{-k}) = 0$ ($\tilde{\varphi}(p)$ is an event function), $c_k$ are any complex numbers such that $\mu(x) \geq 0$ for all $x$. Then

$$\int_{-\infty}^{\infty} \varphi'_x(|x-y|)\mu(y)dy = \int_{-\infty}^{\infty} \varphi'_z(|z|)\mu(x-z)dz =$$

$$= \sum_{k=-n}^{n} c_k \exp(ip_k x) \int_{-\infty}^{\infty} \varphi'_z(|z|) \exp(-ip_k z)dz.$$

Here $\varphi$ is a function of the class (1.5). Therefore,

$$\int_{-\infty}^{\infty} \varphi'_z(|z|)\exp(-ip_k z)\,dz = \sqrt{2\pi}\; p_k\, \tilde{\varphi}(p_k) = 0 \quad \text{for} \quad k = -n,\ldots,n\,,$$

and

$$\int_{-\infty}^{\infty} \varphi'_x(|x-y|)\mu(y)dy = 0, \quad x \in (-\infty, \infty).$$

This means that the function $\mu(x)$ is a solution of Eq. (2.2).

## APPENDIX B: A MEAN ENERGY DENSITY OF PERIODICAL STATES

Consider the *L*-periodical state of the medium with some bounded continuous or piecewise continuous density $\mu(x)$, $\mu(x+L) = \mu(x)$. The full energy (2.4) of such medium is infinite. However, a mean energy density of the medium can be written as

$$u = \lim_{r\to\infty} \frac{1}{2r}\left(\frac{1}{2}\int_{-r}^{+r}\int_{-\infty}^{+\infty} \mu(x)\varphi(|x-y|)\mu(y)dydx\right).$$

Substituting $r_n = L/2 \cdot n,\ n = 1,2,\ldots$, for $r$, we get

$$u = \lim_{n\to\infty} \frac{1}{2nL}\int_{-nL/2}^{nL/2} \mu(x)\left(\int_{-\infty}^{+\infty} \varphi(|x-y|)\mu(y)dy\right)dx\,.$$

**Lemma 1B.** *For any bounded continuous or piecewise continuous periodical density*

$$\mu(x) = \sum_{k=-\infty}^{+\infty} c_k \exp(ip_* kx), \quad p_* = 2\pi/L\,, \tag{B.1}$$

*and any potential* $\varphi(r)$ *belonging to the class (1.5),*

$$\int_{-\infty}^{+\infty} \varphi(|x-y|)\mu(y)dy = \sum_{k=-\infty}^{+\infty} c_k \int_{-\infty}^{+\infty} \varphi(|x-y|)\exp(ip_* ky)dy = \sqrt{2\pi}\sum_{k=-\infty}^{+\infty} c_k \tilde{\varphi}(p_* k)\exp(ip_* kx) \tag{B.2}$$

*holds.*

*Proof.* We rewrite the left part of (B.2) in the form

$$\int_{-\infty}^{+\infty} \varphi(|x-y|)\mu(y)dy = \lim_{N\to\infty} \int_{-NL/2+x}^{NL/2+x} \varphi(|x-y|)\mu(y)dy\,, \tag{B.3}$$

where $N$ are integers. This improper integral is convergent because the function $\varphi$ is absolutely integrable and the function $\mu$ is bounded continuous or piecewise continuous. We consider the functions $\mu_N$ and $\varphi_N^x$ belonging to the Hilbert space $L^2\left([-NL/2+x, NL/2+x]\right)$ of square-integrable functions on $[-NL/2+x, NL/2+x]$:

$$\mu_N(y) = \mu(y) \quad \text{for} \quad y \in [-NL/2+x, NL/2+x],$$

$$\varphi_N^x(y) = \varphi(|x-y|) \quad \text{for} \quad y \in [-NL/2+x, NL/2+x].$$

Then

$$\int_{-NL/2+x}^{NL/2+x} \varphi(|x-y|)\mu(y)dy = \int_{-NL/2+x}^{NL/2+x} \varphi_N^x(y)\mu_N(y)dy = \left\langle \varphi_N^x, \mu_N \right\rangle.$$

Here $\langle , \rangle$ is an inner product. If $\left\{e_m\right\}_{m=-\infty}^{\infty}$ are the orthonormal basis functions of this space:

$$e_m(z) = \exp(i2\pi mz/NL)/\sqrt{NL} = \exp(imp_*z/N)/\sqrt{NL},$$

then by (B.1) we obtain

$$\mu_N = \sum_{m=-\infty}^{\infty} \left\langle e_m, \mu_N \right\rangle e_m = \sum_{k=-\infty}^{\infty} \left\langle e_{kN}, \mu_N \right\rangle e_{kN} = \sqrt{NL} \sum_{k=-\infty}^{\infty} c_k e_{kN},$$

$$\varphi_N^x = \sum_{m=-\infty}^{\infty} \left\langle e_m, \varphi_N^x \right\rangle e_m = \sum_{m=-\infty}^{\infty} \varphi_{N,m}^x e_m / \sqrt{NL},$$

and

$$\int_{-NL/2+x}^{NL/2+x} \varphi(|x-y|)\mu(y)dy = \left\langle \varphi_N^x, \mu_N \right\rangle = \sum_{k=-\infty}^{\infty} \varphi_{N,kN}^x c_k. \tag{B.4}$$

Here

$$\varphi_{N,m}^x = \sqrt{NL} \left\langle e_m, \varphi_N^x \right\rangle = \int_{-NL/2+x}^{NL/2+x} \varphi_N^x(y) \exp(-imp_*y/N)dy$$

and

$$\varphi_{N,kN}^x = \int_{-NL/2+x}^{NL/2+x} \varphi_N^x(y) \exp(-ikp_*y)dy = \int_{-NL/2+x}^{NL/2+x} \varphi(|x-y|) \exp(-ikp_*y)dy =$$

$$= \exp(ikp_*x) \int_{-NL/2}^{NL/2} \varphi(|z|) \exp(-ikp_*z)dz = 2\exp(ikp_*x) \int_{0}^{NL/2} \varphi(|z|) \cos(kp_*z)dz. \tag{B.5}$$

It is easy to show that the series $\sum_{k=-\infty}^{\infty} \varphi_{N,kN}^x c_k$ in (B.4) is uniformly convergent on the set of positive integers $N$:

(a) since the series (B.1) is convergent, $\sum_{k=-\infty}^{+\infty} |c_k|^2 < \infty$;

(b) according to (B.5), $\varphi_{N,kN}^{x} = \frac{2\exp(ikp_*x)}{k^2 p_*^2}\left(-\varphi'(0) + (-1)^N \varphi'(NL) - \int\limits_0^{NL/2} \varphi''(|z|)\cos(kp_*z)dz\right)$; since the function $\varphi$ belongs to the class (1.5), there exists a number $C$ such that $|\varphi_{N,kN}^{x}| < C/k^2$ for any $N > 0$;

(c) $|\varphi_{N,kN}^{x} c_k| < \left(C^2/k^4 + |c_k|^2\right)/2$ for any $N > 0$;

(d) since the serieses $\sum\limits_{k=-\infty}^{\infty} C^2/k^4$ and $\sum\limits_{k=-\infty}^{\infty} |c_k|^2$ are convergent, the series $\sum\limits_{k=-\infty}^{\infty} \varphi_{N,kN}^{x} c_k$ is uniformly convergent on the set $\{N\}$ (Weierstrass test [37, p.21]).

By (d) it is possible to calculate the limit by “term by term” [37, p.24]:

$$\lim_{N\to\infty} \sum_{k=-\infty}^{\infty} \varphi_{N,kN}^{x} c_k \overset{\text{(d)}}{=} \sum_{k=-\infty}^{\infty} (\lim_{N\to\infty} \varphi_{N,kN}^{x}) c_k .$$

Then, according to (B.3) and (B.4), we get

$$\int\limits_{-\infty}^{+\infty} \varphi(|x-y|)\mu(y)dy = \lim_{N\to\infty} \sum_{k=-\infty}^{\infty} \varphi_{N,kN}^{x} c_k = \sum_{k=-\infty}^{\infty} (\lim_{N\to\infty} \varphi_{N,kN}^{x}) c_k .$$

According to (B.5) and (1.6), $\lim\limits_{N\to\infty} \varphi_{N,kN}^{x} = \sqrt{2\pi}\,\tilde{\varphi}(p_*k)\exp(ip_*kx)$. (B.2) holds. ■

As a result, we obtain

$$u = \sqrt{\pi/2} \lim_{n\to\infty} \frac{1}{nL} \int\limits_{-L\cdot n/2}^{+L\cdot n/2} \mu(x)\left(\sum_{k=-\infty}^{+\infty} c_k \tilde{\varphi}(p_*k)\exp(ip_*kx)\right)dx .$$

**Lemma 2B.** *For any bounded continuous or piecewise continuous periodical density* (B.1) *and any potential* $\varphi(r)$ *belonging to the class* (1.5)*,*

$$u = \sqrt{\pi/2} \sum_{k=-\infty}^{\infty} |c_k|^2 \tilde{\varphi}(p_*k). \tag{B.6}$$

*holds*.

For

$$\mu(x) = \mu_0 + \sum_{k=1}^{\infty} \mu_k \cos(p_*kx + \alpha_k) ,$$

the equation (B.6) is transformed into (2.10).

## APPENDIX C: THE PROOF OF PROPOSITION 2

As we have shown, the density (5.1) must be equal to zero on some intervals. Since $\mu(x)$ tends to (4.4) as $\min \tilde{\varphi}(p_*) \to -0$ and $\mu(x)$ is an even periodical function, these intervals are concentrated around the points $\{x_k\}$ such that $p_* x_k = \pi + 2\pi k$, $k = 0, \pm 1, \pm 2, \ldots$ (see Fig. 1(b)). Hence there exists some $\Delta > 0$ such that

$$\mu(x) = 0, \ \ p_* x \notin \Omega_\Delta, \ \text{ and } \ \mu(x) \neq 0, \ \ p_* x \in \Omega_\Delta, \tag{C.1}$$

where $\Omega_\Delta = \bigcup_{k=-\infty}^{\infty} (-\pi + \Delta + 2\pi k, \pi - \Delta + 2\pi k)$. Moreover, since the medium is equilibrium, Eq. (2.1) holds, that is,

$$\int_{-\infty}^{\infty} \varphi'_x(|x - y|)\mu(y)dy = 0 \ \text{ for } \ p_* x \in \Omega_\Delta. \tag{C.2}$$

**Lemma 1C.** *For any bounded continuous or piecewise continuous periodical density* (5.1) *and any potential* $\varphi(r)$ *belonging to the class* (1.5),

$$\int_{-\infty}^{\infty} \varphi'_x(|x - y|)\mu(y)dy = \sum_{k=1}^{\infty} \mu_k \int_{-\infty}^{\infty} \varphi'_x(|x - y|)\cos(p_* ky)\,dy = \sqrt{2\pi} \sum_{k=1}^{\infty} \mu_k p_* k \tilde{\varphi}(p_* k) \sin(p_* kx).$$

The proof is like the proof of Lemma 1B. We use this lemma and define

$$Q(z) \equiv \sqrt{2\pi} \sum_{k=1}^{\infty} \mu_k p_* k \tilde{\varphi}(p_* k) \sin(kz) = \int_{-\infty}^{\infty} \varphi'_x(|x - y|)\mu(y)dy, \ \ z = p_* x. \tag{C.3}$$

The following is true:

- $Q'(z)$ is a continuous function on the interval $[-\pi, \pi]$ (this fact is easy to prove because the function $\varphi(r)$ belonging to the class (1.5) and $\mu(x)$ is a bounded continuous or piecewise continuous function).
- $Q(z)$ and $Q'(z)$ are periodic functions with period $2\pi$.
- By (C.2) $Q(z) = 0$ for $z \in (-\pi + \Delta, \pi - \Delta)$. Therefore, $Q'(z) = 0$ for $z \in [-\pi + \Delta + \varepsilon, \pi - \Delta - \varepsilon]$, $\varepsilon > 0$.

Therefore, the Fourier series of $Q'(z)$ converges to zero uniformly on the interval $[-\pi + \Delta + \varepsilon, \pi - \Delta - \varepsilon]$, $\varepsilon > 0$ (the Riemann lemma [37, p.328]), and the Fourier series (C.3) of $Q(z)$ can be differentiated term by term on any interval $[-\pi + \Delta + \varepsilon, \pi - \Delta - \varepsilon]$, $\varepsilon > 0$ (the theorem on term by term differentiation [37, p.29]), that is,

$$Q'(z) = \sqrt{2\pi} \sum_{k=1}^{\infty} \mu_k p_* k^2 \tilde{\varphi}(p_* k) \cos(kz) = 0 \ \text{ for } \ z \in (-\pi + \Delta, \pi - \Delta).$$

Since $Q'(z)$ is a periodic function, this means that

$$\sum_{k=1}^{\infty} \mu_k (p_* k)^2 \tilde{\varphi}(p_* k) \cos(p_* kx) = 0 \text{ for } p_* x \in \Omega_\Delta .$$

Since $\tilde{\varphi}(p_* k) = \alpha /(p_* k)^2$ for all $k \geq 2$, we rewrite this equation as

$$\mu_1 p_*^2 \tilde{\varphi}(p_*) \cos(p_* x) + \alpha \sum_{k \geq 2} \mu_k \cos(p_* kx) = 0, \quad p_* x \in \Omega_\Delta .$$

From here,

$$\sum_{k \geq 2} \mu_k \cos(p_* kx) = \mu_1 \varepsilon \cos(p_* x), \quad p_* x \in \Omega_\Delta , \tag{C.4}$$

where $\varepsilon = -\tilde{\varphi}(p_*) p_*^2 / \alpha$. Then by (5.1), (C.1), and (C.4), we obtain

$$\mu(x) = \begin{cases} \mu_0 + \mu_1 (1 + \varepsilon) \cos(p_* x), & p_* x \in \Omega_\Delta \\ 0, & p_* x \notin \Omega_\Delta \end{cases} . \tag{C.5}$$

We are left to find $\Delta$ and $\mu_1$ for the medium with the mean density $\mu_0$. From (5.1), we have

$$\mu_0 = \frac{1}{L} \int_{-L/2}^{L/2} \mu(x) dx, \quad \mu_1 = \frac{1}{L/2} \int_{-L/2}^{L/2} \mu(x) \cos(p_* x) dx, \quad L = 2\pi / p_* .$$

Substituting (C.5) for $\mu(x)$, we get

$$\mu_0 = \frac{p_*}{2\pi} \int_{(-\pi + \Delta)/p_*}^{(\pi - \Delta)/p_*} \mu(x) dx = \mu_0 \left( 1 - \frac{\Delta}{\pi} \right) + \mu_1 \frac{1 + \varepsilon}{\pi} \sin \Delta$$

$$\mu_1 = \frac{p_*}{\pi} \int_{(-\pi + \Delta)/p_*}^{(\pi - \Delta)/p_*} \mu(x) \cos(p_* x) dx = 2\mu_0 \frac{\sin \Delta}{\pi} + \mu_1 (1 + \varepsilon) \left( 1 - \frac{\Delta}{\pi} - \frac{\sin 2\Delta}{2\pi} \right) .$$

These equations form a homogeneous system of two linear algebraic equations for $\mu_0, \mu_1$:

$$\begin{cases} \mu_0 \Delta - \mu_1 (1 + \varepsilon) \sin \Delta = 0 \\ 4\mu_0 \sin \Delta + \mu_1 \left( 2\pi\varepsilon - (1 + \varepsilon)(2\Delta + \sin 2\Delta) \right) = 0 \end{cases} . \tag{C.6}$$

This system has a non-trivial solution only if the determinant of its matrix is equal to zero:

$$\begin{vmatrix} \Delta & -(1 + \varepsilon) \sin \Delta \\ 4 \sin \Delta & 2\pi\varepsilon - (1 + \varepsilon)(2\Delta + \sin 2\Delta) \end{vmatrix} = 0 .$$

From here

$$\Delta + \frac{1}{2} \sin 2\Delta - 2 \frac{\sin^2 \Delta}{\Delta} = \pi \frac{\varepsilon}{1 + \varepsilon} . \tag{C.7}$$

If (C.7) holds, the solution of the system (C.6) is

$$\mu_1 = \mu_0 \frac{\Delta}{(1+\varepsilon)\sin\Delta}. \tag{C.8}$$

As a result, by (C.5) we obtain (5.2). This completes the proof of the proposition.

## APPENDIX D: THE PROOF OF PROPOSITION 3

Let $\mu(x)$ is a integrable density of the medium with the total mass of $m = \int\limits_{-\infty}^{\infty} \mu(x)dx$. For the Fourier transformation

$$\tilde{\mu}(p) = \frac{1}{\sqrt{2\pi}} \int\limits_{-\infty}^{\infty} \mu(x)\exp(-ipx)dx,$$

the following holds:

$$\left|\tilde{\mu}(p)\right| = \frac{1}{\sqrt{2\pi}} \left| \int\limits_{-\infty}^{\infty} \mu(x)\exp(-ipx)dx \right| \leq \frac{1}{\sqrt{2\pi}} \int\limits_{-\infty}^{\infty} \left|\mu(x)\exp(-ipx)\right|dx =$$

$$= \frac{1}{\sqrt{2\pi}} \int\limits_{-\infty}^{\infty} \left|\mu(x)\right|dx = \frac{1}{\sqrt{2\pi}} \int\limits_{-\infty}^{\infty} \mu(x)dx = \tilde{\mu}(0).$$

For $\tilde{\varphi}(p) < 0$, the energy (2.7) of the medium satisfy to the condition

$$U = \sqrt{\pi/2} \int\limits_{-\infty}^{\infty} \tilde{\varphi}(p)\,|\,\tilde{\mu}(p)\,|^2\, dp \geq \sqrt{\pi/2}\,|\,\tilde{\mu}(0)\,|^2 \int\limits_{-\infty}^{\infty} \tilde{\varphi}(p)dp. \tag{D.1}$$

Since $\tilde{\mu}(0) = m/\sqrt{2\pi}$ and $\frac{1}{\sqrt{2\pi}} \int\limits_{-\infty}^{\infty} \tilde{\varphi}(p)dp = \varphi(0)$, the inequality (D.1) can be rewritten as

$$U \geq m^2\varphi(0)/2 \tag{D.2}$$

It is easy to see that the right part of (D.2) is equal to the energy of the medium with the “point mass” density $\mu(x) = m\delta(x-a)$, where $a$ is a coordinate of the point mass:

$$U \overset{(2.4)}{=} 1/2 \int\limits_{-\infty}^{\infty} \int\limits_{-\infty}^{\infty} \mu(x)\varphi(|\,x-y\,|)\mu(y)dxdy =$$

$$= m^2/2 \int\limits_{-\infty}^{\infty} \int\limits_{-\infty}^{\infty} \delta(x-a)\varphi(|\,x-y\,|)\delta(y-a)dxdy = m^2\varphi(0)/2$$

This means that the energy of the medium tends to be minimal when its density $\mu(x)$ tends to the “point mass” density $m\delta(x-a)$, that is, the medium is unstable and tends to be unlimitedly condensed.